\documentclass[11pt,a4paper]{article} 
\usepackage{hyperref,url,graphicx}
\usepackage[round]{natbib}
\usepackage{enumitem}
\usepackage{setspace,color}

\newcommand{\bd}{\begin{description}} \newcommand{\ed}{\end{description}}
\newcommand{\be}{\begin{enumerate}} \newcommand{\ee}{\end{enumerate}}
\newcommand{\bit}{\begin{itemize}} \newcommand{\eit}{\end{itemize}}
\title{Shaky foundations: Statistical issues in calibration of insulin and C-peptide measurements}

\author{Professor J L Hutton,\\ Department of Statistics,  University of Warwick\\
Dr A L Wilson,\\ School of Mathematics and Maxwell Institute for Mathematical Sciences,\\ University of Edinburgh}
 \date{Corresponding author: J.L.Hutton@warwick.ac.uk}

\begin{document}

\maketitle

\abstract{Judges and juries often assume that laboratory tests produce entirely reliable results. This has allowed claims that the only possible explanation for certain recorded measurements is a criminal act. Allegations that nurses have poisoned patients by injecting them with insulin have resulted in a few nurses being arrested and convicted. 
This article examines the quality control processes used for immunoassay procedures for insulin and C-peptide routinely used in UK hospitals. Current quality control standards implemented by the UK national external quality assessment services (NEQAS) for  hospital laboratory insulin and C-peptide immunoassays are not fit for purpose. Measurements are calibrated to moving targets. The approach to quality control is out of date and confused. 
Isolated results from hospital laboratories are completely unsuitable as a basis for criminal convictions. Good calibration and modern quality control would be of considerable benefit for hospital laboratories. Collaboration between experts in statistical quality improvement and professionals working in clinical and laboratory science needs to be encouraged. The role of professional statisticians in assessing quality should be promoted.} 

{\bf keywords} Calibration, criminal conviction safety, forensic statistics, laboratory standards, quality control

\section{Introduction}

The investigation of Lucy Letby, a neonatal nurse, in regard to deaths or unexpected collapses of infants under her care at the Countess of Chester Hospital (CoCH) was initially based on circumstantial evidence collected without regard for established procedures for investigating a cluster of events \citep{DoH2011}. There was no evidence of Ms Letby doing any harm \footnote{This was stated, for example, in evidence provided to the government Thirlwall Inquiry investigating the deaths at the hospital \citep{gutfeeling}: `The consultants explained that their allegation was based on the nurse being on shift on each occasion an infant died (although not necessarily caring for the infant) combined with `gut feeling',
There was no other evidence or history to link [the nurse] to the deaths, and her colleagues had expressed
no concerns about her practice.'}. The police of Cheshire Constabulary (CC) and the expert witnesses whom they instructed therefore sought to find incidents which could be interpreted as showing Ms Letby harming an infant.  The jury in the criminal trial was allowed to treat their decisions about each charge as evidence for guilt in subsequent charges, so the prosecution wanted to begin with apparently obvious and specific harmful actions\footnote{Judge Goss directed the jury `If you are satisfied so that you are sure in the case of any baby that they were deliberately harmed by the
defendant then you are entitled to consider how likely it is that other babies in the case, who suffered unexpected collapses, did so as a result of some unexplained or natural cause rather than as a consequence of some deliberate harmful act by someone.'}.

The medical consultants at the neonatal unit searched through the medical notes, and came across results of blood tests for insulin and C-peptide from the Royal Liverpool University Hospital (RLUH) laboratory which they decided, months or years after the tests, were unusual\footnote{Results for Baby F were sought in June 2017 almost two years after the test ``Is there any way to identify from badger a list of babies with prolonged hypoglycaemia \ldots" \citep{ThirlwallDrZA}}. The crown prosecutor relied on a particular interpretation of two sets of measurements reported  from immunoassay tests by a hospital laboratory. 

There are serious statistical concerns about these insulin and C-peptide measurements, concerns which require no 
physiological or immunological knowledge. Insulin and C-peptide measurements have to be interpreted in the context of blood glucose measurements \citep{shen19}. Low blood sugar or high insulin levels due to genetic conditions or other clinical or scientific explanations are not addressed here, nor the biochemical engineering reality that ``Errors in immunoassay are intrinsic, unpredictable, variable, random and insidious" which, if ignored, has serious clinical consequences \citep{ismail26}.
The absence of physical evidence of tampering and Ms Letby's absence from the unit for one of incidents are also not discussed.  Good applied statistics reveals problems with the measurements, quality standards and reasoning.   

Of course, detailed clinical and engineering knowledge complements statistics, and collaboration is important in general. However, the focus of this article is entirely on the statistical deficiencies of UK quality control procedures and the prosecution case.     


\subsection{The crown prosecutor's case on insulin}

 The crown prosecutor based his case on the allegation that the \emph{only reasonable conclusion} from  the reported insulin and C-peptide values was that two babies were deliberately poisoned with insulin. The ratio of the reported values was said to indicate that exogenous insulin was the only possible explanation. 
The two sets of results which were selected by the prosecution were:

F: Baby F's blood sample results were ``a very high insulin measurement of 4,657 (extremely high) and a very low C-peptide level of less than 169. This combination of extremely high insulin and very low C-peptide levels is \emph{conclusive evidence} of Baby F having received exogenous insulin. Someone gave him insulin. Someone poisoned him." (Opening, 158 emphasis added). 

L1: Baby L``the (insulin) reading was at the very top of the scale that the equipment was capable of measuring. There was no correspondingly high level of C-peptide: it was within the normal range. The \emph{only explanation} for this anomaly is that what was being measured was synthetic insulin" (Opening, 301, emphasis added). \\
L2: ``As I said earlier, the level of insulin was greater than the range that the assay can measure." (Opening, 304)\\
L3: ``Baby L's sample provided readings of 264 picomoles per litre for C-peptide and 1,099 picomoles per litre for insulin." (Transcript)

Despite the assertion that Baby L's insulin reading was at the ``very top of the scale that the equipment was capable of measuring", it was less than a quarter of the reported reading for Baby F (1099 versus 4657). A further contradiction in the statements is that the level for Baby L was beyond the range of measurement (and not just at the top). To understand the validity of test results, the range of measurement needs to be clearly defined. 
 
Despite the above issue, which should have been immediately apparent at trial, the judge told the jury: ``There is no evidence to doubt the reliability of the test results." This direction was particularly problematic in combination with the assertion from the crown prosecutor that: ``this [evidence of insulin poisoning] assists and informs you in relation to the cases of other children who suffered sudden and unexpected collapses for which there was, at the time, no apparent medical explanation". 

No statistician could agree with these statements, either with respect to the absence of evidence or the reliability of the tests. In this paper, we detail why this is the case.

Measuring insulin and C-peptide in blood samples is not like measuring height and weight, which can be done directly, simply and cheaply. To obtain accurate measurements of insulin and C-peptide requires expensive machines and materials as well as technical skill \citep{Jones2023}. For practical reasons health services have to use routine laboratory tests which can provide results fairly quickly, and cheaply. Such tests are less accurate and have higher variance.

\subsection{Measurement units and range}

When a patient is being treated, individual test results would not necessarily be taken as definitive. The need for repeated or additional tests would be considered, alongside any possible alternative explanations for any readings. Laboratory test results would be considered in the context of a patient's medical history and current state. Extreme results would usually be followed up to confirm diagnosis or treatment options. Similarly, the Forensic Science Regulator guidance requires evaluation of forensic samples to include consideration of two (or more) competing, mutually exclusive explanations for results (propositions) \citep[\S 4.6]{fsrdeo26}. 

The first sensible statistical response to being told measurements are high, and the ratio is unexpected, is to ask about the scales of measurement and the definitions of ``high" and ``unexpected ratio".  The prosecution's opening speech did not give units of measurement for F, nor any comparison to explain what ``very high" means. Also, any older statistician would query the simultaneously reported glucose reading of ``999.0 mmol/L", as ``999" was a standard warning or missing value code in the 20th century. As insulin levels and the ratio of insulin to C-peptide measurements cannot be interpreted correctly without a simultaneous glucose measurement\footnote{This was clearly stated on Baby L's test results \citep{ThirlwallBabyL}}, the meaning of ``999.0 mmol/L" is critical. A report of  ``999.0 mmol/L" for glucose could mean that a machine malfunctioned, or did not give a reading, or that no measurement was taken or recorded. 

A quick web search, open to any inquiring mind, found 95\% reference intervals for fasting insulin of  2.52-13.14 $\mu$U/mL, 15.2-79.2  (pmol/L), for adults \citep{schra24}. As the  measurements had skew distributions, the results were presented as median.  A log-Normal distribution is typically used when working with such distributions.  There are two measurement units in common use in publications, the International System of Units (SI) picomoles per litre  (pmol/L) based on mass and  pharmacological international units (IU/ml or U/ml) which relate to biology \citep{knopp19}. The RLUH reports use pmol/L; research articles typically use  micro-International Units per millilitre ($\mu$U/mL).
 An older conversion, used by RLUH in 2016 \citep{ThirlwallBabyL}, was 100 pmol/L = 14.4 $\mu$U/mL and 1 $\mu$U/mL = 6.94 pmol/L\footnote{\url{https://en.wikipedia.org/wiki/International_unit}, accessed 2026-08-07}. \citet{knopp19} give 1 $\mu$U/mL = 6 pmol/L as the correct conversion.
 
The characteristics of the patient are clearly important for interpretation, and one cannot assume that reference levels for adults are relevant to adolescents or children, particularly infants, especially premature infants.  Even before checking for differences between adults, children and neonates, one should notice that the measurements given in the trial are at least 14 times the upper reference limit. 
   For Baby F, the reported measurements are 60 to 300 times higher. Perhaps the insulin levels were high, but the next step is to consider children.

\citet{colli19} reported insulin results for children which are higher than the levels for adults in \citet{schra24}.  \citet{colli19} log transformed insulin concentrations to achieve normality and reported back-transformed means and standard deviations.
fasting serum insulin levels for inpatient children age 5--18 years of 20.1  $\mu$U/mL, with standard deviation (sd) of 15.9 $\mu$U/mL and for outpatient children of 14.1  $\mu$U/mL, sd 15.6  $\mu$U/mL. 
Two hours after an oral glucose tolerance test, insulin levels were six to eight times higher, 111.3  $\mu$U/mL, sd 151.1 $\mu$U/mL \citep[Table 1]{colli19}. The inpatient and outpatient fasting and post-glucose insulin means in International System of Units (SI) are 139.6,  97.9, 773.0 pmol/L respectively. 
The substantial increase in means demonstrates the relevance of glucose measures in interpreting immunoassay results. \citet{zamir2024} report median insulin about a week after birth, from blood taken before feeding through the gut (intravenous feeding would typically be continuous) from very low birth weight infants of 183.8 pmol/L, higher than for children. 

Baby L's reported reading is consistent reports for children who received a high dose of glucose (1.75 g/kg) in the previous two hours  \citep{colli19}. Baby L was being fed dextrose intravenously (Opening 301), so a statistician would not be unduly surprised by an insulin reading of 1099 pmol/L, 158 $\mu$U/mL 
compared to a mean of 111.3  $\mu$U/mL.
 The means and standard deviations in \citet[Table 1]{colli19} are arithmetic. Using these in a log-Normal distribution, the probability of a  child given glucose recording a value of at least  158 $\mu$U/mL is 19.2\%, or about one in five. 
 The probability of at least 4657 pmol/L, 658 $\mu$U/mL,  for  baby F is 1.2\%.  
Hence, a statistician would explore with laboratory technicians and clinicians a more detailed review of studies of reference intervals for babies, including neonates. To state the obvious, neonates are even younger than adults than children are, and might well have different, higher, ranges of measurements.  The quality of the studies, particularly the selection of participants, the patterns of missing data, and the conditions under which the blood samples were taken would be part of the review. 

There are significant variations between commercial C-peptide assays, and relevant population-based reference data might be unavailable \citep{jones13}. The time since last nutritional intake affects the blood levels, and interpretation should consider elapsed time and nutritional composition \citep{maddaloni22}. 
  \citet{andersen13} studied children with Type 1 diabetes, as C-peptide is used to assess endogenous insulin secretion. They concluded: ``During the past 27 years initial (stimulated) C-peptide as well as the rate of C--peptide decline  seem to have increased.  The rate of decline was affected significantly by age, GAD65A, and IA, but not BMI Z-score or initial C-peptide."  
The youngest child in \citet{colli19} was 5 years old, so evaluating results from premature babies would require either additional data or very strong assumptions for extrapolation. Results in 2024 on 48 babies born weighing less that 1500 gm showed a strong association between gestational age and blood glucose and hormones including C-peptide and insulin \citep{zamir2024}.

Baby F's C-peptide reading was coded as $<169$ picomoles per litre. Possible explanations are that the computer programme embedded in the machine truncated readings between the limit of detection and 169 pmol/L as $<169$ pmol/L\footnote{Personal communication}. A NEQAS report in the court bundle had a data recording error: the  insulin reading was swapped with that of C-peptide, but a response by the RLUH to a freedom of information request stated that this was a manual transcription error and ``No patient results are manually transcribed within the lab.". 

 The readings for Baby F ($< 169$- pmol/L) and Baby L (264 pmol/L) were not necessarily unusual for premature twin neonates. One would need to know whether their endocrine systems were functioning adequately:  ``those with type 1 diabetes typically have a plasma C-peptide that is consistently below the lower limit of the normal range as determined from healthy non-diabetic controls matched for body weight (i.e. usually below 0.2-0.4 nmol/L)", i.e. 200-400 pmol/L \citep{maddaloni22}.  
 Their mothers' medical records would also have to be considered \citep[\S 3.1]{ismail26}.

 There are no published reference standards for blood levels of insulin or C-peptide in premature neonates, or for the joint distribution of insulin,  C-peptide and blood glucose, let alone standards which simultaneously report the effects of maternal factors on neonatal endocrinology.


\section{UK national standard quality assurance for insulin and C-peptide}

It is expedient to use cheaper tests for general clinical practice. It is not necessary or expedient to ignore the lack of accuracy of these results. The RLUH laboratory duly provides a red letter warning {``\color{red} Please note that the insulin assay performed at RLUH is not suitable for the investigation of factitious hypoglycaemia. If exogenous insulin administration is suspected as the cause of hypoglycaemia, please inform the laboratory to that the sample can be referred externally for analysis.}". The implication of the red letter warning is that more accurate measurement of insulin and C-peptide is possible.  For insulin, such an analysis would use different methods such as variations on liquid chromatography mass spectrometry, as noted in a review by \citet{shen19}.  

In 2022, the problems of standardisation reported by \citet{jones13} remained, although  several societies have tried to harmonise C-peptide results \citep{maddaloni22}. C-peptide measurements therefore have a limited role in the management of diabetes \citep{jones13}. Concerns that measurements from different laboratories are not comparable, methods are not adequately standardised  and there are no agreed reference standards for particular patient populations \citep{maddaloni22} were ignored when the RLUH results  were accepted in a murder trial.

\subsection{What should ``performing well" mean?} 

Statistical quality control started over a century ago, in 1924, when  W.A. Shewhart sketched a control chart. His book followed \citep{shewh31}. Development has continued for a century. Quality control procedures in toxicology often use reference materials, where some quantity of interest associated with that material is known with a high degree of accuracy, for example having been estimated using the best available method. The measurement process to be checked can be tested on the reference material, with the measurement obtained for the quantity of interest assessed against the quantity of interest known with high accuracy. In this way, the accurate measurement from the reference material is treated as a target value. 

A quality control procedure with as high precision as is feasible should be agreed. The measurements taken as part of this procedure would be regularly assessed for drift against the target value, and the variance for repeated measurements of the reference materials estimated.  Target values of varying concentrations within the range to be reported by the method would be measured by this procedure. The process for taking and reporting measurements for the reference materials would be the same as that used for unknown materials. There would be strict rules for dealing with outliers that are the same for both reference and unknown materials. The concentrations measured for the reference materials would be reported back to the overseer of the quality control for checking. 

Other sources of variation need to be considered as part of the quality control procedure. These sources might include specimen collection, identification, handling, storage or transport, and report formatting or transcription after analysis. Differences between people or machines involved in the processes might also be important.

By assessing the performance of the laboratories and methods against reference materials, it is possible to aim for some consistency, or at least to gain understanding of the sources and size of variation.
The manufacturers and laboratories would be informed of deviations from the target values, and would be expected to make adjustments or re-calibrate in order to reduce the discrepancies. Actual practice is described below.

Just as established methods for investigating clusters of events were ignored by CoCH, CC and the Crown Prosecution Service (CPS), it  seems that UK National External Quality Assessment Service (UK NEQAS) is unaware of these well established methods, as they are not used.

\subsection{What does UK NEQAS mean by ``performing well" in general?} 

For some tests, it can be difficult to obtain reference materials with sufficient accuracy. For example, there may be no manufacturer producing reference materials at the concentrations required, or an accurate method for testing reference materials might be unavailable or expensive. In this case, alternative solutions to obtaining a target value are required, introducing additional errors to the quality control process that need to be checked and included in the measurement uncertainty. This seems to be the situation for insulin and c-peptide immunoassay tests, because the external quality control procedure set out in the NEQAS guidelines does not calculate target values using high quality measurements taken from reference materials, even for insulin. 
 
The 2025 UK NEQAS handbook for states that great importance is given  ``to validation of target values, rather than simply accepting consensus means as the ``correct" result. Target values should be accurate and stable, but this is difficult to achieve for peptide hormones, where reference methods are largely unavailable"  \citep[\S9.2]{UKNEQAS25}. It is not clear how any meaningful validation of target values can be done without reference materials and methods.

\subsubsection*{General UK NEQAS statistical criteria} 

Instead of high quality reference material measurements, UK NEQAS compares results across ``methods" (i.e. different types of machines and tests). Various statistics, discussed below, are reported which give the impression of precision. Results from the laboratories which use these methods are part of the routine UK NEQAS reports provided by the Guildford Peptide Hormones Scheme.

Since at least 2008,  NEQAS has provided a moving target for laboratories: an all laboratories trimmed mean (ALTM)\citep{UKNEQAS08}. As concentrations from a range of biological samples are typically skew, the measurements are typically summarised on a logarithmic scale. The ALTM is a geometric mean calculated using a subset of the measurements returned from the laboratories:  despite its importance, the rate of trimming is included at the end of the handbooks rather than alongside the ALTM description \citep{UKNEQAS08,UKNEQAS25}.

The aim of an ALTM is to derive a robust estimate of the central tendency.  However, statisticians might regard this as unsuitable even for quick, cheap routine measurements if the properties of the estimator reveal systematic biases or instability, which  is the case, as we see below (Section \ref{models}). Further, there is additional selection of results, as not all laboratories will return results, and laboratories can return incomplete results. For example, more results returned for insulin than for C-peptide.
 
The targets are based on batches of three reference material samples sent out about every six weeks.  Laboratories analyse the samples and report their measurements back to NEQAS. The target values are then computed using these measurements, across methods and laboratories.  Thus, the position of the goal posts per batch depends on which laboratories submit results for these samples, which subset of measurements are submitted, and the methods and machines used by those laboratories (see section \ref{models}). 
Further, each batch of three samples will be checked against a different distribution, depending on which laboratories return measurements, and the methods used.  

Laboratories are allowed to exclude `blunders'\footnote{``reported values that the responsible laboratory would wish to amend if they were called to its attention" \citep{healy79}.}, or gross errors. It is not clear how many blunders are permitted.  The 2008 handbook provides a description of blunders and how they should be reported, but not a number \citep[\S8.e]{UKNEQAS08}. The 2025 guidelines contain the contradictory information that one blunder is allowed in a scheme year \citep[Limits of Acceptable Performance, P16]{UKNEQAS25} and that two blunders are allowed in 18 samples \citep[Limits of Acceptable Performance, P29]{UKNEQAS25}. The 2008 handbook correctly notes that gross errors that might also occur with patient samples cannot be excluded as blunders \citep[Amendments after the receipt of reports, p 10]{UKNEQAS08}, but this warning is absent from the 2025 handbook. If the standard is 1 in 9, or 1 in 18, this is higher than our familiar level of concern of 5\%. 
An example of a blunder might be given by \citet[Limits of Acceptable Performance, p 24]{UKNEQAS25} where the result for specimen 977 insulin (pmol/L) is  970, target 378, but the  bias is left blank, instead of reporting +156. For specimen 976, the much smaller absolute bias of 28.7 is flagged in red.  

Models for the sources of variance and errors is required to fully understand performance of the statistics used by UK NEQAS, as discussed in section \ref{models}.  

\subsubsection*{2015-2016 UK NEQAS statistical criteria}

The 2008 UK NEQAS handbook provides the reference for the standards used for the reports in R v Letby. This stated ``reference methods are not available" for peptide hormones \citep{UKNEQAS08}. 
The analytical performance scores are ``BIAS", described as a cumulative mean percentage deviation from your (sic) target, and ``VAR", a measure of the consistency of your bias \citep{UKNEQAS08}. Hereafter, the terms BIAS and VAR are used to refer to these NEQAS definitions. 

Laboratories and methods are compared using geometric trimmed means, and geometric coefficients of variation (GCV) expressed as a percentage \citep[page 21]{UKNEQAS08}.  The GCV is intended  as a measure of the scatter of the raw data,    an aspect of their quality. 
The GCV is defined as $ (e^{\mathrm{LSD}} -1) \times 100.$ This is the same as the definition used in the 2019  NEQAS handbook for peptide hormones and related substances \citep[p27]{UKNEQAS2019}, which references \citep{kirkw79}. Therefore, it seems the definition is from \citet{kirkw79}. \citet{kirkw79} intended the GCV to provide  a concise and easily understood expression for the size of multiplicative variation. 
 
The GCV is an example of the confusion about which statistics are helpful in quality control.  The definition of coefficient of variation (CV) is the ratio of the standard deviation to the mean. Quality control professionals prefer to consider the signal to noise ratio, mean to standard deviation \citep{box88}. A large signal to noise ratio, or small CV, imply that a method can measure with precision. A signal can reliably be distinguished from noise.

However, \citet{kirkw79}  defined a geometric coefficient of variation (GCV) of $Z$  ``to be (GSD-1) $\times$ 100, the standard deviation  of $\log(Z)$ expressed anti-logarithmically as a percentage" \citep[page 908, lines -5 to -3]{kirkw79}. This does not standardise by the mean, and appears to result from a confusion in notation (see section \ref{gcv}). 
  \citet{kirkw79} notes that ranges of 80\% to 125\% of the mean,  result from a GCV of 25\% (1/4). In order to be considered to have poor performance, a laboratory has to have BIAS greater than $\pm 25\%$ or VAR greater than 25\% \citep[Appendix B]{UKNEQAS08}. It is not clear what the justification for these requirements is -- the 25\% GCV in \citet{kirkw79} is only given as an example, without any clear interpretation. 
  
The handbook provides a worked example that shows that the sample target ALTM trims at least 10\% of the (natural log of) results returned for each sample. This is a 5\% trimmed mean, by the definition introduced by \citet{bickel65}. The targets for the three samples in a batch can be based on different numbers of results from the laboratories, as trimming is by sample. 
The target in the worked example is based on 25 measurements, and has a trimmed mean very close to the full mean, as a symmetrical set of results is used. This is very different from the results shown in Figure \ref{CfInsulin}, where means and GCVs vary substantially between methods and no symmetry is evident.

The worked example then shows how to calculate a ``linear estimate of the standard deviation (LSD)" of the natural log values, using an approximation to the standard deviation to avoid calculations which require numbers to be squared. The approximation requires an ``unbiasing factor" to be looked up in \citet{healy79}. 
This approximation was provided for use by laboratories which did not have access to computers, and which did not even wish to calculate a variance from the log values. This approximation was still in use in 2016. As above, the GCV is defined as $ (e^{\mathrm{LSD}} -1) \times 100,$ which is an approximation to the incorrect formula given by \citet{kirkw79}. 
 There is no consideration of the accuracy of the approximation with larger sample sizes and different degrees of trimming. 

A laboratory's BIAS and VAR are based on up to 18 (6 batches of 3) measurements.  However, the definition of BIAS is not the statistical definition of bias. It is another 5\% trimmed geometric mean, this time of the differences between reported laboratory measurements for a sample from that sample's target ALTM, as a percentage above or below 100. For each individual sample, this percentage bias, hereafter called ``Pbias", is: \\
Pbias= 100 (sample result - target)/target = (measurement/ALTM - 1) $\times$ 100.  \\ 
  The Pbias is correlated with the ALTM in general, as the ALTM includes most measurements. 
  Similarly, VAR is not a variance, but is the GCV of the Pbiases. 
 To assess the performance of individual laboratories, the Pbias values across the last six sets of three samples returned  by the laboratory are plotted against time. 
If we assume that the sample target ALTM is accurate, in the worked example for laboratories, the trimmed mean of the natural logarithms of the recovery of the target (i.e. the trimmed mean of the $\ln(\mbox{Result}/\mbox{Target})$) is 0.0396 ln(pmol/L) and the LSD is 0.119, but the true sample standard deviation (of the trimmed recoveries) is 0.094, only 79\% of the LSD. The associated coefficients of variation on the log-scale are 3.0 and 2.4 respectively \citep[p 26]{UKNEQAS08}.   The true mean log recovery (untrimmed) is -0.0129 ln(pmol/L), a small negative bias compared to the sample target ALTM, with sample standard deviation  0.300 ln(pmol/L), considerably higher. The associated CV is 23, showing how the trimming allows evidence of gross variation to be suppressed. 
The BIAS is 4.0\%, and VAR, the GCV of the Pbias, is 12.5\% ($\mathrm{VAR} = \mathrm{GCV} = \left(e^{\mathrm{LSD}} - 1\right) \times 100$). This laboratory would be well within the UK NEQAS acceptable limits, as both results are less than 25\%. In ordinary statistical terms, on the original scale, the mean of the laboratory's estimates is 98.7\% of the true (as caveat) mean, which sounds reasonable. However, the 95\% confidence interval for individual recoveries is 52.6\% to 185.3\%, so the measurements will typically be substantially under-- or over--estimated. A measurement half or twice the correct value would not be beyond reasonable doubt. 

  What is the interpretation of accepting 25\% BIAS?  
The implication is that individual measurements have to be interpreted with caution, as they are expected to vary widely.
  Consider insulin samples with true values of 100 or 800 pmol/L, similar to mean values for fasting and post-glucose for children \citep{schra24}. If a child's insulin levels were exactly 100 or 800 pmol/L, a 25\% Pbias means the machine reported results would be in the ranges (80, 125) pmol/L and (640, 1000) pmol/L. 
  For a method with Pbias$=15\% $ (see Roche in Figure \ref{CfInsulin}), measurements for insulin levels of 100 pmol/L 
  recorded in the range 92 pmol/L to 144 pmol/L are acceptable to UK NEQAS, without any information on the pattern of over-- or under--estimation.

There is no justification for accepting average percentage biases up to 25\% or a variance in these biases of up to 25\%. 
The continued use of a crude approximation to a standard deviation which ignores 10\% or more measurements for 40 years demonstrates the dangers of non-specialists repeating methods without understanding, or perhaps even considering, the meaning and validity of the original sources.

\subsubsection*{2025  UK NEQAS statistical criteria}
Even by 2025, UK NEQAS did not use higher precision measurements, but still set a `target value' based on trimmed means of the results returned by laboratories \citep{UKNEQAS25}.  
The trimming definition has changed:
``The chosen method is that of 10\% Healy, which involves trimming the lowest and highest 10\% of results on datasets where $n>4$" \citep[p21]{UKNEQAS25}. This is a less rigorous standard than before, or perhaps the result of not understanding the definition of a 10\% trimmed mean. The standard deviation and the coefficient of variation of this ALTM are also provided. A curiously lax approach is taken to laboratories which submit fewer than 5 readings:  ``Where there are $<$5 participants that have submitted results the data set is not trimmed and the standard deviation and coefficient of variation are not calculated, this ensures a robust SD while still allowing it to be displayed for smaller method groups."\citep[\S9.2]{UKNEQAS25}
It is not clear in what sense the standard deviation is robust.

\label{ABC} 
\citet[pages 15-16]{UKNEQAS25} uses the Pbias to assess difference from the ALTM in two scores: A and B scores.
The Pbias values, further trimmed to exclude the highest and lowest 10\% of results, are averaged to produce a so-called B-score \citep[P 15-16 of 29]{UKNEQAS25}. As for the BIAS in the 2008 handbook, laboratories are expected to achieve a B-score for insulin, C-peptide (and Insulin Like Growth Hormone-1, IGF-1) of less than 25\%\footnote{It is unclear whether the B-score has the same definition as the BIAS in the 2008 handbook as an equation for the B-score is not given}. 
The A (accuracy) score is the Pbias transformed to be comparable across analytes by an unspecified empirical degree of difficulty factor. If the degree of difficulty factors are greater than one, this appears to lower standards even further.

A trimmed average bias from 6 batches of samples seems a very low standard. Of 18 samples, 1 or 2 measurements could be excluded as blunders with three more (20\% of 16 or 17) excluded to trim the mean. These excluded samples could have a bias considerably in excess of 25\%. After excluding these points, the remaining 13 or 14 of the samples only require an average bias under 25\%.
 
Another metric used to assess the performance of laboratories is the C-score. The C-score is defined as the standard deviation `adjusted to take into account the degree of trimming' of the last 18 Pbias  values \citep[P29]{UKNEQAS25}. It is not clear how the standard deviation is defined, or whether the C-score is the same as VAR in the 2008 handbook, as no equation is given. The C-score for a laboratory can be adjusted if a manager regards some values as atypical or having undue influence \citep[C-Score, P16]{UKNEQAS25}.  The C-score is a poor measure of variability of the Pbias, as it is affected by several factors \citep[p15]{UKNEQAS25}. 

To assess uncertainty in the ALTM, \citet[p16]{UKNEQAS25} reports the Standard Uncertainty (SU) statistic\footnote{``The inclusion of this statistic is a requirement for UKAS ISO17043:2023 Accreditation."} and has switched to expressing the standard CV as a percentage instead of using the label GCV, without comment or real explanation. The description of the SU is:\\
``The SU is calculated as outlined in ISO 13528 using the formula 1.25*[SD/SQRT n]. The `n' used in this calculation relates to a post trimming value (where appropriate) not the `n' value listed on reports. The target is considered valid if `u' is less than 0.3*SD. It is our reading of the algebra that, when you re-arrange the equations, if n$<$18 it is impossible to pass. As such any results with a n$<$18 should be interpreted with caution."  

First consider the SU: we assume $u = 1.25 $SD$/\sqrt{n}.$ The formula for `SD' is not given. One assumes that the usual sample variance is used: $SD^2$ =sum of squared deviations divided by $n$ or $n-1.$ According to \citet[p19]{ISO22proficiency}, the factor 1.25 is intended to express errors in the estimation of the mean through use of a robust trimmed mean; the $\sqrt{n}$ might be an attempt to consider a standard error. In the NEQAS handbook p16, the SU seems to relate to the trimmed mean. However,  for specimen 976, the ALTM has SD=20.72 with n=61  (Page 26 left, heading ``detailed report page 1"). Substituting into the formula for SU gives $ 1.25 \times 20.72/ \sqrt{61} = 3.32,$  not 3.78.  
The SD of the ALTMs for  976 and 977 are at least twice as large as the SD for any individual method, which confirms that the target is poorly defined and irrelevant.  

Second, the criterion for the validity of the target appears to confuse two different standard deviations. If `SD' has the same definition, then the UK NEQAS interpretation is correct -- this is simply a complicated statement about sample size.  
A valid result requires $u = 1.25 \times $SD$/\sqrt(n) < 0.3 \times $SD, or $n > (1.25/0.3)^2 \approx 17.36.$ 
However, the intention of the ISO standard is to ensure that uncertainty in the estimation of the target is negligible \citep[p24]{ISO22proficiency}. Simply requiring $n\geq 18$ does not achieve this aim. While it is sensible to be cautious about results from small samples, this definition of `valid'  is entirely independent of any and all data.  It is also not clear how results ``should be interpreted with caution" in cases where $n<18$. As fewer than 18 samples per method are typically returned, almost all methods will fail if the trimmed mean is calculated separately for each method. The special provision for $n<5$ becomes even more curious.

The definition of a valid SU might have been intended to compare the standard error of the trimmed means, inflated by 25\%, to some external standard of acceptable variation. For a given external $s,$ with $SE= SD/\sqrt{n}, u< 0.3 s \Rightarrow 1.25 se < 0.3 s \Rightarrow se < 0.24 s. $ 

\subsubsection*{Conclusions on UK NEQAS performance evaluation}

 The UK NEQAS handbook states an aim: ``Provide professionally led and scientifically based schemes with a primarily educational objective" \citet[p4]{UKNEQAS25}. However, the reports produced over several years suggest that less learning has been achieved that might have been, if statistical quality control had been understood and implemented.  Different methods consistently produce substantially different results over successive months\citep[P 27, right]{UKNEQAS25}. The results are not comparable between laboratories. 
 
The summary statistics and standards presented in various UK NEQAS reports are not clearly defined, making it impossible to determine whether or not they are fit for purpose. Based on what is presented, the statistics and standards seem to be poorly chosen, and of little relevance to the aim of ensuring that laboratories provide well calibrated, meaningful results. An ambiguous statistic, SU, combined with an incorrect or incomprehensible definition of ``valid" is not consistent with professional scientific standards for reporting uncertainty. 

The UK NEQAS is a proficiency testing scheme, i.e. one that compares results across laboratories and methods rather than using certified reference materials.  The standards of the UK Forensic Science Regulator \citep[Section 94]{fsrcoc25} require that, in addition to proficiency testing, laboratories carrying out toxicological drug testing calculate their measurement uncertainty using certified reference materials, and compare this measurement uncertainty to a centrally set standard. If the standard is not met, work must be stopped. It is not clear whether laboratories providing immunoassay results for forensic analysis carry out this reference material testing in addition to participating in the UK NEQAS scheme. If they do not, we would question whether the results are suitable in a forensic context. The standards of the Forensic Science Regulator that would be applicable to other types of drug testing should also apply to immunoassay tests in this context.

\subsection{What did ``performing well" mean in R v L Letby?} 

The evidence presented to the Court by a consultant clinical biochemist (Dr Wark)  whose roles included being Scheme Director at UK NEQAS for trace elements and peptide hormones concluded: ``there had been \emph{no apparent issues whatsoever} with the ability of the Royal Liverpool hospital's laboratory (RLUH) to detect levels of both insulin and C-peptide and the laboratory had been performing well in the scheme" (emphasis added). The biochemist's statement of good performance was based on the 2008 NEQAS procedure described above. The biochemist considered that the ``bias" and the ``variance" of this bias revealed no issues with RLUH. An internal RLUH quality control assurance was also mentioned. 
 
The RLUH laboratory used a Roche Elecsys method. The routine UK NEQAS report on the RLUH laboratory 23 May 2016 results are shown in Figure \ref{rluh20260523}. 

The reported Pbiases for the three insulin test samples were ``23.4\%, 19.9\% and 788.4\%"; all measurements were higher than the target. The BIAS (displayed as `BIAS(\%)') was reported as 19.4\%,  less than the other two values,  19.9\% and 23.4\%. As this is a summary over six batches, it implies that RLUH results had increased its positive bias. The third result (for 897) was ignored when calculating the bias (see below). For C-peptide, the reported BIAS was 18.7\%, with the Pbiases from the three samples listed as 22.6\%, 13.8\% and -85.1\%. The negative Pbias is equivalent to a ratio of 0.15 (130/873.5).  

Any alert reader should notice the obvious: the large Pbiases in insulin and C-peptide for the third sample (897). An insulin measurement of 130 pmol/L, and a C-peptide measurement of 873.5 pmol/L (i.e. swapping the two results) would give Pbiases of 20.0\% and 10.1\% respectively, within the lax range allowed by UK NEQAS. Did RLUH simply enter the readings in the wrong place, a transcription error, or blunder? 
A later Freedom of Information request confirmed that this result was indeed a recording error, switching the insulin and C-peptide results for test sample 897 \citep{FOI-insulin-outlier26}. The RLUH either failed to notice this blunder, or failed to follow the requisite procedures \citep[\S8.e]{UKNEQAS08}. 
 The UK NEQAS report simply omits the error in calculating the performance statistics. There was no procedure in 2015 or 2016 for informing the laboratory of its blunder, only procedures for a laboratory to inform UK NEQAS.  In her testimony, Dr Wark testified that blunders are telephoned to the laboratory, but it is not clear whether a laboratory records such calls.  
 

The anticipated ranges of analyte concentrations  used by NEQAS scheme are $< 10 - 1000$ pmol/L  for insulin and  $< 100 - 4000$pmol/L for C-peptide \citep[7.1 Specimens]{UKNEQAS25}.
For baby F, the high reported insulin measurement, 4657 pmol/L is 1.16 times (16\% above) 4000 pmol/L, the upper end of the NEQAS range for C-peptide analyte concentration, but 4.7 times the insulin limit. The reported C-peptide measurement of  $<169$ pmol/L is well within the range for insulin analyte concentration. To a statistician, a recording error is a very likely explanation: if it is unusual, check whether there is a mistake.  The RLUH FOI response asserted that the recording error seen for the test sample could not be repeated for patient results. Although  results were manually transcribed within the laboratory for the NEQAS returns, results for hospitals are not \citep{FOI-insulin-outlier26}. It is our understanding that this issue was not discussed at trial as part of the biochemist's evidence.
 However, the transcription error for NEQAS is consistent with another explanation, that the results for the twin babies F and E were swopped. Baby E was on a prescribed insulin infusion.  The RLUH received samples for both twins on 5th August 2015 and relabelled them ``Twin A" and ``Twin B”. The twins shared a first name initial, as well as birthdate, surname and ward, so might easily be confused. \footnote{Personal communication, Prof. Carola G. Vinuesa, MD PhD FAA FAHMS FMedSci FRS, 2026-12-15}

It is clear that it is not unusual to have large biases in results. The 2008 quality control standards allow 17-22\% of the Pbiases to be excluded (assuming 1 or 2 blunders and 10\% trimmed, rounded up). In the 2025 handbook this increases to 26-31\% (1 or 2 blunders and 20\% trimmed). Even those not excluded could easily have a Pbias in excess of 50\% as the only requirement is that the BIAS (2008) or B-score (2025) is less than 25\%, and both are averages. Both NEQAS handbooks give example insulin results with Pbiases of the order of 50\%. Further, it is not clear why RLUH were reporting results for baby F that were far outside the range for insulin tested using the NEQAS scheme. If the sample from baby F had been diluted to bring it within range, this could increase the size of the error, as the act of diluting introduces uncertainties. It would be important to measure and report the increased uncertainty alongside the result to avoid misinterpretation. If the sample had not been diluted, then it is not validated by the NEQAS scheme, which only validates results up to 1000 pmol/L for insulin. Thus, evidence from the biochemist from UK NEQAS is irrelevant for this result, and evidence as to the reliability of the method for insulin levels higher than 1,000 pmol/L is needed for interpretation of the result in court. 

While NEQAS standards might be sufficiently accurate for a quick, cheap test in a routine medical context, they are clearly woefully inadequate for the high standard of proof needed in a criminal trial. In contrast, as above, Forensic Science Regulator standards for drug drive testing quality control (a less serious crime than murder) are far more stringent \citep[Section 94]{fsrcoc25}. Rather than reporting a raw result, laboratories are required to allow for a conservative estimate of the measurement error, and must subtract two times this standard deviation from the reported report. 


\subsection{What is typical of ``performing well"?} 

Figure \ref{CfInsulin} provides an example of the variation in reported insulin measurements between methods, for three samples measured 64 times in 2016. C-peptide results were only returned for 55 samples, an instance of missing data. The general decrease in GCV with increasing means is surprising, as the use of the log transform is intended to stabilise the variance. Some counts are difficult to reconcile. For example, in the upper part, Abbott Architect is shown as providing 11 sets of results for three samples, but only 10 contribute to the estimates of medians and quartiles of bias and variance. The discrepancy is reversed for Roche Elecsys.

Abbott Architecture insulin means are similar to the target ALTM. Immulite and Beckman Access have  means 
about 20\% lower than the ALTM.  The Roche means are consistently 14\% higher than the ALTM\footnote{Modular and Cobase 411 are subsets of Roche Elecsys} and Siemens measurements at least higher 24\%.  What is the interpretation of such measurement errors, which are similar to those observed across methods for three different samples shown in Figure \ref{CfInsulin}? 


The lowest GCV for an ALTM is 16.8\% for trimmed mean 91.76 pmol/L; this is the most accurate measurement (Figure \ref{CfInsulin}).
In 2016 GCV  was defined as $(e^{LSD}-1) \times 100$ \citep{UKNEQAS08}. A GCV of 16.8\% therefore gives an estimate of the standard deviation on the log scale for LSD of $\log(1.168)=0.155$. If this is a good estimate of the standard deviation, then the corresponding 95\% confidence interval for a measurement of 91.76 pmol/L is (67.7 \mbox{ pmol/L}, 124.4 \mbox{ pmol/L}), which has statistical and clinical interpretations. A doctor looking at a reported insulin level of 92  \mbox{ pmol/L} would know that it was quite likely to be in the range  (68  \mbox{ pmol/L}, 124 \mbox{ pmol/L}), and would have to make decisions on that basis. Hitting a target  with intervals this wide should not be difficult -- even for the lowest GCV of the three targets.




 The reported median biases range from -31.4 to +34.6, so 31\% below to 35\% above the target. Figure \ref{InsulinBias} plots the lower quartile, median and upper quartile bias, clearly indicating that the different methods dramatically fail to give compatible readings. The numbers produced are very biased measurements of unknown quantities. For example, Siemen's interquartile range for bias fails to overlap with that for any other laboratory. These bias estimates have presumably also been calculated after removing the most extreme values (e.g. after trimming and removing blunders). In practice, one would not know whether a real measurement was extreme or not.  A true reflection of the bias for any method would be even larger than that displayed in Figure \ref{InsulinBias}. The variances also differ by method, Figure \ref{InsulinVar}. Figure \ref{InsulinBiasVar} shows no obvious association between the median biases and median variances, but this does not confirm that the individual biases and variances within methods are independent.
 
There are similar issues with the C-peptide results, Figure \ref{cpepBias}. The means for Immulite, Abbot Architecture, Mercodia are slightly lower than the ALTM, and the Roche measurements are higher. The target is biased by -5\%. Although there are some differences in manufacturers named, it is possible to consider some qualitative comparisons.  Immulite has negative biases, Roche has positive biases for both hormones.
In contrast to the insulin results, Abbott Architect and Siemens C-peptide results are biased downward and are as low as Mercodia. 
 
What is clear is that there is very considerable measurement uncertainty in the results of both the insulin tests and the C-peptide tests and that the degree of measurement uncertainty varies between methods. Different methods are not necessarily measuring the same quantities. In order to  understand how useful the results are, it is necessary to know what is being measured.   As above, this is particularly important in the context of a criminal trial, where a conservative interpretation is usually required.  A statistician would always include a statement of the uncertainty in the results.  The importance of considering uncertainty of measurements, limits of detection and quantification is emphasised in recent guidance \citep[\S 4.7.2]{fsrdeo26}.

Even arbitrary reference standards are useful, provided that they are agreed.  The International System of Units is intended to provide reference standards. Metre rules were original compared to the distance between two marks on an iron bar kept in Paris. The consistent differences in insulin tests and C-peptide readings demonstrate that different methods are not measuring the same hormone concentrations.  An European or international agreement to provide reference samples measured by a more accurate method such as liquid chromatography–mass spectrometry would be valuable. 

 \section{Models for UK quality assurance national standards} 
 \subsection{GCV and signal to noise ratio}
\label{gcv}

Many biochemical quantities, such as hormones, tend to change proportionally, so that sets of measurements have a skew distribution and are sensibly modelled on a logarithmic scale. 

Consider data  $X_i, i=1,2, \ldots n$  that are modelled with a log-normal random variable, so $$Z =\log(X) \sim N(\mu,\sigma^2).$$ The coefficient of variation (CV), $\rho$ for $Z \sim N(\mu, \sigma^2) $ is $\sigma/\mu$ which compares the standard deviation to the mean.  In measurement contexts, one wishes to have little variation around the correct quantity so a small ratio $ \sigma/\mu =  \rho $ is desirable. It is typically expressed as a percentage, or as a (large) signal to noise ratio, $\mu/\sigma.$

\citet{kirkw79} introduced a geometric coefficient of variation (GCV), intending to provide  a concise and easily understood expression for the size of multiplicative variation. He noted that the geometric mean is $e^{\mu},$ but did not define the mean on the original scale of $X$.  
Denote the mean of $X,$  $E[X]$ by $\nu,$ and the variance by Var($X$)=$\tau^2.$   The geometric mean of X, $\lambda=e^{\mu},$ is in general not equal to the arithmetic mean: $\lambda \neq \nu.$  

It is difficult to interpret the standard deviation on the log-scale ($Z$) on the original scale of X. It is easier to interpret an interval.
Understanding that the range $\mu \pm \sigma $ for $Z,$ which is on a log scale, is equivalent to the range $e^{\mu \pm \sigma}$ for $X$ on the original scale is critical for interpretation.
 The parameters $\mu, \sigma^2$ are estimated by the sample mean $\widehat{\mu}= \bar{Z}$ and variance $\widehat{\sigma}^2 = S^2_Z$ of a random sample $Z_i, i=1,2, \ldots n.$ The interval $(\widehat{\mu} -  \widehat{\sigma}, \widehat{\mu} +  \widehat{\sigma})$ is a 67\% prediction interval for the  measurements $Z$ on the log-scale, an interval which would include two-thirds of repeated measurements. 
 The interval $(e^{\hat{\mu} - \hat{\sigma}}, e^{\hat{\mu} + \hat{\sigma}}),$  is a 67\%  prediction interval for the measurements on the original $X$ scale. The limits are, of course, $e^{\hat{\mu}}e^{\pm\hat{\sigma}}$.
 
\citet{kirkw79} defined the geometric standard deviation (GSD) as $e^{\sigma}$ and a geometric coefficient of variation (GCV)  ``to be (GSD-1) $\times$ 100, the standard deviation  of $\log(X)$ expressed anti-logarithmically as a percentage"   \citep[page 908, lines -5 to -3]{kirkw79}.  This is equivalent to  GCV$= 100 (e^{\sigma}-1).$ 
His interpretation  of $\alpha = 25\%$ shows that his intention is to give an interval for the measurements on the $X$ scale: ``the limits of the range (for X) are obtained by multiplying and dividing ($e^\mu$) by $(100+\alpha)/100$." By his definition of the GCV, the factor $(100+\alpha)/100$ is equal to $e^{\sigma}$ in the expression for the transformation of limits calculated on the log-scale to the original scale. The reason for the expression GCV is not clear, and no guidance is provided on interpreting the interval. 
\citet{box88} notes that for $Z$ and $X$ defined as above,  
\[ \nu = e^{\mu + \sigma^2/2}, \/ \: \tau = \nu \sqrt{(e^{\sigma^2} -1)},\]
hence the coefficient of variation of $X,  \zeta =  \tau/\nu,$    is $\sqrt{(e^{\sigma^2} -1)},$ which does not depend on the  mean. It is not equal to the CV for Z, $\rho=\sigma/\mu.$
The standard deviation on the log scale, $\sigma,$ is $\sqrt{\log(1+\zeta^2)}, $ so with  GCV defined as $\zeta, \widehat{\sigma}= \sqrt{\log(1+GCV_X^2)}.$ The choice of name in  \citep{kirkw79} might arise from this, or the equalities $e^{\mu \pm \sigma}= e^{\mu (1 \pm \sigma/\mu)} =  e^{\mu (1 \pm \rho)}.$

The correct formula is  used for online  definitions of the GCV. For example, the \%GCV is defined by Wolfram\footnote{E.g. \url{https://mathworld.wolfram.com/GeometricCoefficientofVariation.html}} (despite referencing \citep{kirkw79}), as
$$\%GCV=100\sqrt{\left(\exp(\widehat{S}_Z^2)-1\right)}. $$

In fact, the interpretation by \citet{kirkw79} can be an approximation to the correct definition. The approximation requires  $\sqrt{e^{\sigma^2}-1}=e^\sigma-1$. For small $\sigma$, Taylor expansions give $\sqrt{e^{\sigma^2}-1} \approx \sigma \approx e^\sigma-1$, but this will break down for large $\sigma$. A GCV of 25\% under the definition of \citet{kirkw79} gives $e^{\sigma}=1.25$, $\sigma=\log(1.25)$. Under the correct definition, the GCV is 22.6\%. 

The \citet{kirkw79} interval  $\mu \pm \sigma $ on the log scale is equivalent to $(e^{\mu}/GSD, e^{\mu} \times GSD)$ on the original scale, where $GSD=e^{\sigma}=(GCV/100+1)$. 
Rather than considering, say, a 95\% interval: 
$ (e^{\mu -1.96 \sigma}, e^{\mu+ 1.96 \sigma}),$ which would include the true measurement 19 times in 20,   an arbitrary interval of 25\% for his definition of GCV is given as an example in \citet{kirkw79}, without any clear interpretation, and then recommended by NEQAS as the standard for VAR.

\subsection{Statistical properties of UK NEQAS targets}  
 \label{models}
The ALTM is used by NEQAS as an estimate of the true concentration of insulin or C-peptide in an analyte. It is now a 10\% trimmed mean which removes 20\% of measurements: for a sample of size $N$, the lowest and highest $t=\lfloor(N/10)\rfloor$ (10\% is rounded down) observations in a sample are removed before the mean is calculated.  Trimmed means are optimal estimators for a mean based on i.i.d random variables under certain assumptions, such as a few extreme values \citep{lugosi21}.

Consider a random variable $Y$ with distribution function $F_y(y,\theta),$ with mean $\nu,$ variance $\tau^2.$ 
 The robustness, bias and efficiency of $T$  as an estimator of the mean of $Y$ are clearly functions of $F_y(y).$ 
For a symmetric distribution with symmetric trimming, a trimmed mean would be an unbiased estimator of the mean. 
 Although NEQAS calculations are on a log scale, the assumption that this results in a symmetric distribution for the quantities of interest has to be assessed. 

The general expression for the asymptotic distribution of a trimmed mean from \citet{stigler73} simplifies with symmetrical trimming ($\alpha=0.1, \beta= 0.9=1-\alpha, \beta-\alpha = 0.8$) of a continuous distribution. The notation $T$ will now be used for a 10\% trimmed mean, with the proportion trimmed suppressed. Let the 10th and 90th percentiles be denoted $a=F_Y^{-1}(0.1)$ and $b= F_Y^{-1}(0.9),$ and assume that the probability density function, $f_Y(y,\theta),$  exists. We define
\[\nu_T = (\beta-\alpha)^{-1} \int_a^b y f_Y (y) dy \] and 
 \[\tau_T^2 = (\beta-\alpha)^{-1}  \int_a^b y^2 f_Y (y) dy - \nu_T^2. \]
In general, $\tau_T^2$ will not equal $\tau^2,$ the variance of $Y,$ though for symmetric distributions (and other particular cases) $\nu_T$ will be $\nu,$ the expected value of Y \citep{bickel65}. 

 \citet{stigler73} demonstrates that asymptotically,  $T$ is  a normal random variable with
\[M = \sqrt{N}(T- \nu_T) = \frac{W_1 + (b-\nu_T) W_2 + (a-\nu_T) W_3}{\beta - \alpha}\]
\[ = 1.25 (W_1 + (b-\nu_T) W_2 + (a-\nu_T) W_3),\] 
where $W_1$ is independent of $W_2, W_3.$ The $W_l$ are distributed as $W_1 \sim N(0,(\beta - \alpha) \tau^2),$ 
$W_l \sim N(0,\alpha(1-\alpha)), l= 2, 3$ 
and $\textrm{Cov}(W_2, W_3) = -\alpha(1-\alpha).$

The mean of $M$ is 0, i.e. $T$ is unbiased for $\nu_T$, but in general  $\nu_T$ will not equal the mean of Y.  The variance of $T$ is
\[\zeta^2 = \frac{(\beta - \alpha) \tau_T^2  + \alpha \beta \{ (b-\nu_T)^2+(a-\nu_T)^2\} -2 \alpha^2 (b-\nu_T)(a-\nu_T)}{(\beta - \alpha)^2} \] 
\[= 1.25 \tau_T^2  + (9/64)\{ (b-\nu_T)^2+(a-\nu_T)^2\} - (2/64) (b-\nu_T)(a-\nu_T) \] 
\[\approx 1.25 \tau_T^2  +0.14\{ (b-\nu_T)^2+(a-\nu_T)^2\} - 0.03 (b-\nu_T)(a-\nu_T). \]
The variance of $T$ for a sample of size $N$ is $\zeta^2/N.$
The variance of the trimmed mean increases as the amount of trimming increases,  and depends on the 90th and 10th percentiles. 
As expected, the heavier the tails of $Y,$ the larger the absolute values of the quantiles $a$ and $b,$ the greater the variance of the trimmed mean. Correlation between the quantiles minimally reduces the variance. 

 For a standard normal random variable, the 10\% trimmed mean for a sample of size $N$ is distributed as N($0,1.06/\sqrt{N
 }$) \citep[Theorem 3.1.a]{bickel65}, so it is unbiased and the variance is inflated by about 6\% relative to the variance of the sample mean (the standard deviation is inflated by about 3\%). 

However, it is clear that the results which UK NEQAS assures are not symmetrical, nor are they well modelled as normal random variates.
%
 
\subsection{Simple statistical models for UK NEQAS 2008 approach}
As the UK NEQAS operates without reference standards,  we can only consider the performance of 5\% or  10\% trimmed means in general terms. 
A simple model for NEQAS type method comparisons defines  random variables $X_{i,k,t} \sim N(\mu_{kt}, \sigma^2_{tk})$ for the log measurements,  for samples $k= 1,2,3$  batches $t=1,2,\ldots 6$ from laboratories $ i=1,2, \ldots I,$  with the assumption of independence between laboratories, samples and batches. Each batch of three samples might be returned by a different number of laboratories. A rigorous approach would consider the choice of the $\mu_{kt}$ to ensure coverage of the relevant range within and across batches. It might be sensible to evaluate whether $\sigma^2_{tk}= \sigma^2, $ on the log scale: to check whether the measurement error is roughly constant over the range for which laboratories are assessed and accepted.

 The NEQAS approach assumes a common mean, $\mu_{kt},$ for each sample in order to estimate the sample ALTM, using all measurements of a sample returned by laboratories. In this case, the target for a sample is $T_{kt}$ a trimmed mean of  the  $X_{i,k,t},$ as an estimator for $\mu_{kt}.$ At least 10\% of laboratory measurements were excluded; with 64 measurements (Figure \ref{CfInsulin}), the lowest and highest four would be excluded.  
 It is not clear how the results for methods used by different laboratories are combined to provide the mean and GCV results for samples (analytes) in Figure  \ref{CfInsulin}. There are between 5 and 8 methods, with mean and GCV given for $n \geq 5,$ so it is likely that the statistics for each method use trimmed means. With 5 numbers, only 3 are left after trimming.

A random effects model provides a more realistic description of the likely sources of variance.  Let $d_{kt}=\mu_{kt}-\bar\mu,$ be the centred log-concentration for sample $kt$ where $\bar\mu$ is the average of the $\mu_{kt}$ over the 18 samples. The effect of laboratories and concentrations are included in the model
\begin{equation}
  X_{ikt} = \mu_{kt} + b_i + c_i\, d_{kt} + \varepsilon_{ikt},
\end{equation}
with $b_i \sim N(\beta,\sigma_b^2), c_i \sim N(\gamma,\sigma_c^2),$ and $\varepsilon_{ikt}\sim N(0,\sigma_{tk}^2).$ The terms $b_i$, $c_i$ and $\varepsilon_{ikt}$ are usually mutually independent, though correlation between $b_i$ and $c_i$ could be included. 
Laboratory bias is captured by $b_i, $ which might arise from calibration or standardisation errors.
Differences in assay specificity or non-linearity are expressed by $c_i.$ 
 The within- and between-assay imprecision or measurement errors, $\varepsilon_{ikt},$ may vary by sample and distribution. 

The BIAS, LSD and VAR for each laboratory are calculated from trimmed samples of up to 18 measurements from six batches of three. Let $Z_{i,k,t} = X_{i,k,t} - \mu_{kt}, \: k= 1,2,3, \:  t=1,2,\ldots 6,$ the difference between laboratory measurements and the associated sample trimmed means. The BIAS is a trimmed mean of 16 values; with 18 observations, the highest and lowest values will be excluded. 

Under a model with untrimmed Gaussian errors, the laboratory BIAS on the original measurement scale, \mbox{$\exp(b_i + c_i\bar d_i)-1,$} 
with $\bar d_i$ average concentration for laboratory $i,$ is estimated from the sample mean, 
 $\bar{Z_i},$ by $\exp(\bar{Z_i})-1$.  The centring means $\bar d_i \approx 0;$ without trimming it would be zero. 
  The approximate estimate of the standard deviation of $Z$ within lab $i,\mathrm{LSD}_i$ is used to calculate  $\mathrm{VAR}_i=\exp(\mathrm{LSD}_i)-1,$ in line with the expression for GCV used by \citet{kirkw79}. Under the random effects model, and assuming GCV=$e^\sigma-1$ (see section \ref{gcv})
  $\mathrm{Var}(Z_{ikt}\mid b_i,c_i)\approx c_i^2\mathrm{Var}(d)+\bar\sigma^2$, so
\[
    \mathrm{GCV}_i = \mathrm{VAR}_i \approx \exp\!\left(\sqrt{c_i^2 s_d^2+\bar\sigma^2}\right)-1, \]
  where $s_d^2$ is the variance of $d$ over the lab's samples and $\bar\sigma^2$ is the average residual variance.

 A large $|b_i|$ gives high BIAS for the laboratory. A high VAR can be caused by a large dose-related bias $\sigma_c$  or imprecision $\sigma_{tk}.$  

The BIAS and VAR for methods are also summarised using medians and interquartile ranges for the 18 specimens in six batches, including single values. There are slight discrepancies in the numbers for subsets of manufacturers.   
 
 A standard random effects analysis could provide more insight into the sources of variance, and be extended to include the methods which are listed in  Figure \ref{CfInsulin}.  In this context, where there is a systematic bias between the methods used by laboratories, the trimmed means $T_{kt}$ will be a biased estimate of $\mu_{kt}$, as the underlying distribution is a mixture of normal random variables which will almost certainly be skew, as we will see. 

 
\subsection{Simple examples}
Consider first the simplest situation, in which there are two methods, modelled by $N(\mu_i,\sigma^2_i), i = 1,2 $ and a proportion $p$ of measurements are from method 1.  
With the NEQAS approach, each $Y_k, k =1,2,\ldots, N $  has probability density function
$$f_Y(y) = p \phi(y;\mu_1, \sigma_1) + (1-p) \phi(y;\mu_2, \sigma_2).$$

This is only symmetrical if:  $\mu_1=\mu_2$ or both $p=0.5$ and  $\mu_1=-\mu_2.$ The first is trivial and does not hold here because it is clear from Figure \ref{InsulinBias} that the means for different methods are not the same; the second can only hold if the mean of $Y$ is centred at zero. 

The distribution of adult height and weight approximately follow a Gaussian (normal) distribution, so this section illustrates the effect of using a trimmed mean in the validation of  hormone measurements on a log scale.  
First consider a `gold standard' method of measurement of a person's weight (mass) 
with mean given by the true value of weight. At 80kg, roughly the average weight of a British adult, the standard deviation is 0.8 kg, which means the coefficient of variation  is 1\%.  This is a signal to noise ratio of 100. Such a method gives results within 1\% of the correct measurement for the average person around two times out of three, and within 2\% of the true value around 19 out of 20 times. This accuracy is typical of ordinary digital bathroom scales \citep{yorkin13}.

Now consider a man, B, who weighs 80 kg: his weight would usually be recorded as between 78.4 kg and 81.6 kg.
There are two people, W and J, who claim to be able to estimate a person's weight accurately by looking at them.  In fact, W consistently underestimates by 2 kg and J overestimates by 2 kg. Their standard deviations are 4 kg and 8 kg, coefficients of variation at average British weight 5\%  and 10\% respectively.  Although on average, W would give the person's weight as 78 kg and J would report 82 kg, the individual reported weights would be in the ranges 70.2 kg to 85.8  kg for W and 66.3  kg to  97.7 kg for J with probability 0.95. 

\begin{figure}    \centering
 \includegraphics[width=\linewidth]{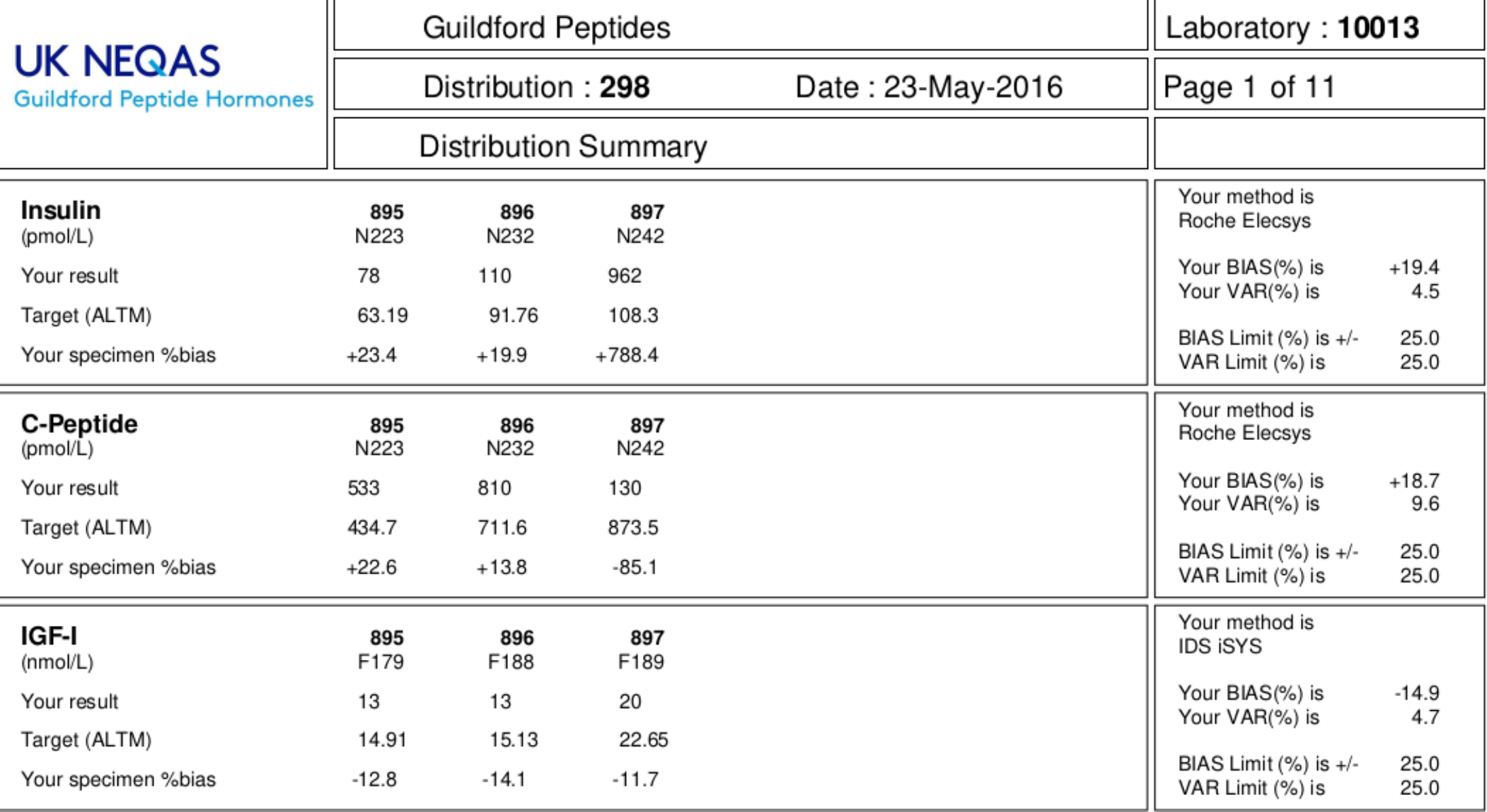}
 \caption{UK NEQAS Report for RLUH 27th May 2016}
 \label{rluh20260523}
 \end{figure}

\begin{figure}    \centering
 \includegraphics[width=\linewidth]{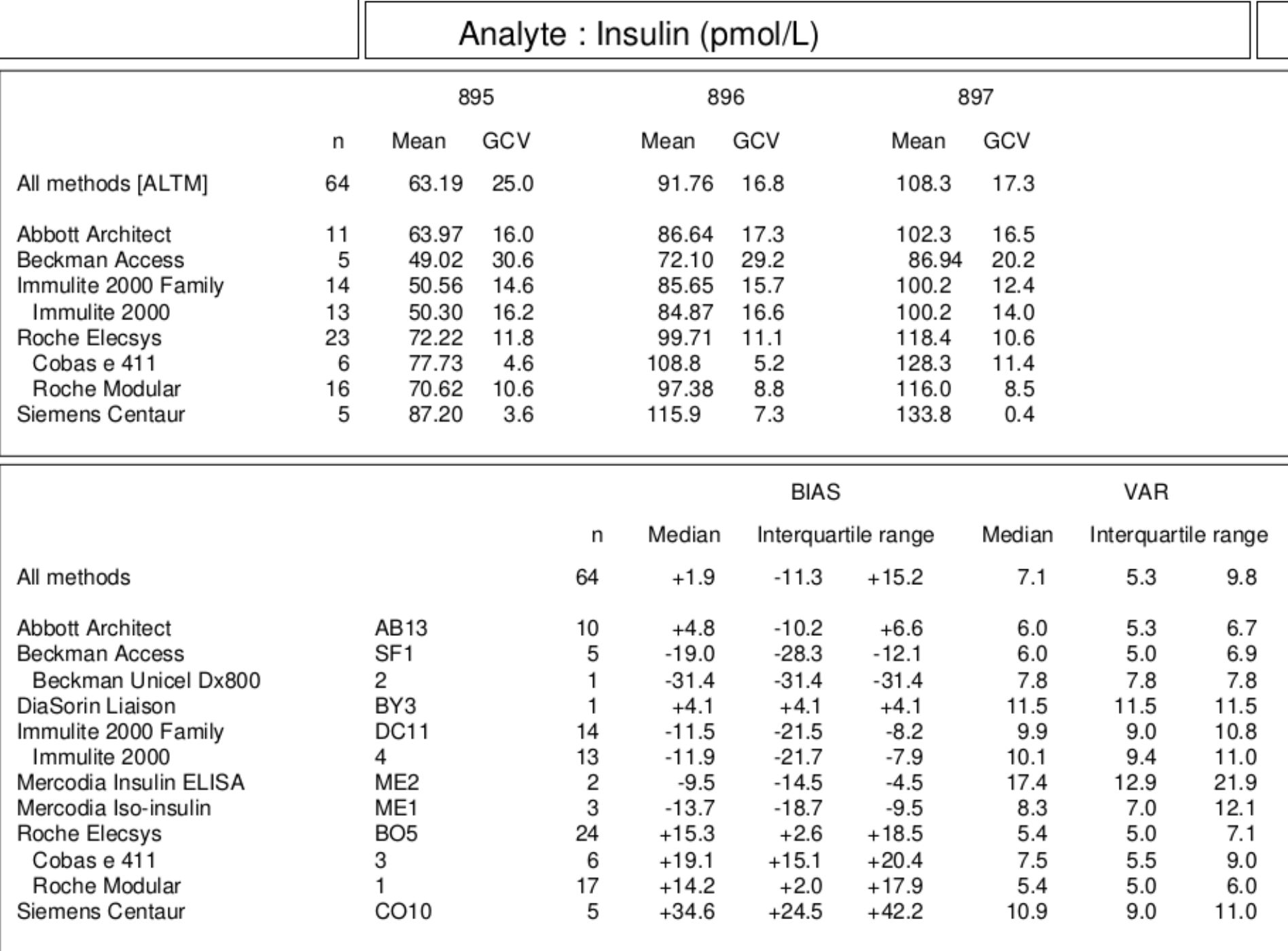}
 \caption{UK NEQAS Report for RLUH 27th May 2016, method comparisons  \label{CfInsulin}}
 \end{figure}

\begin{figure}    \centering
 \includegraphics[width=0.8\linewidth]{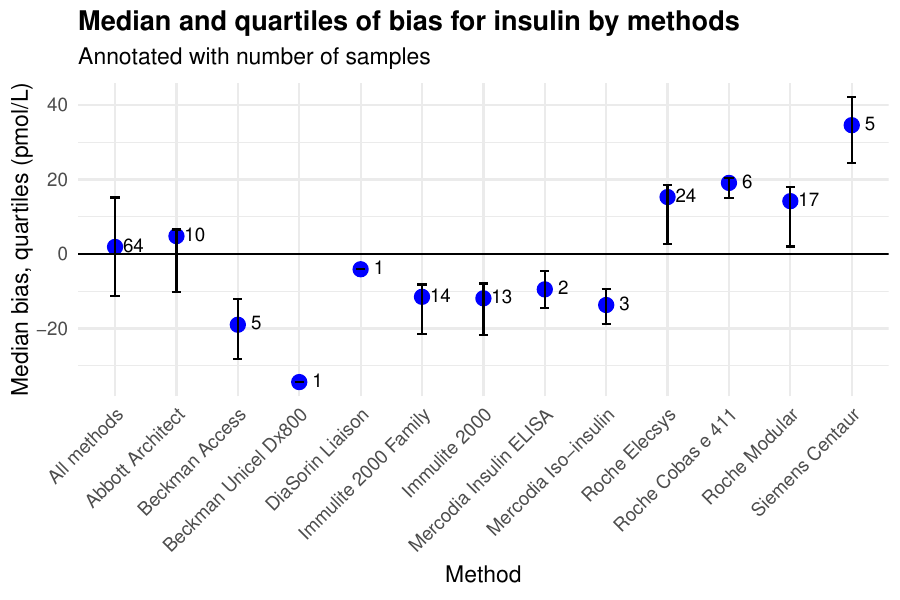}
 \caption{UK NEQAS Report for RLUH 27th May 2016, insulin bias} 
 \label{InsulinBias}
 \end{figure}

\begin{figure}    \centering
 \includegraphics[width=0.8\linewidth]{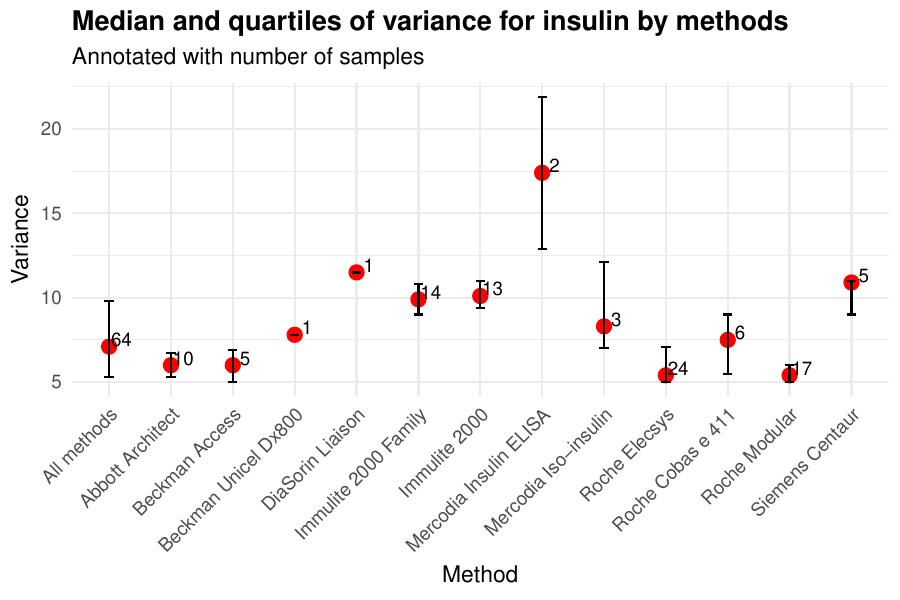}
 \caption{UK NEQAS Report for RLUH 27th May 2016, insulin variance} %
 \label{InsulinVar}
 \end{figure}

\begin{figure}    \centering
 \includegraphics[width=0.8\linewidth]{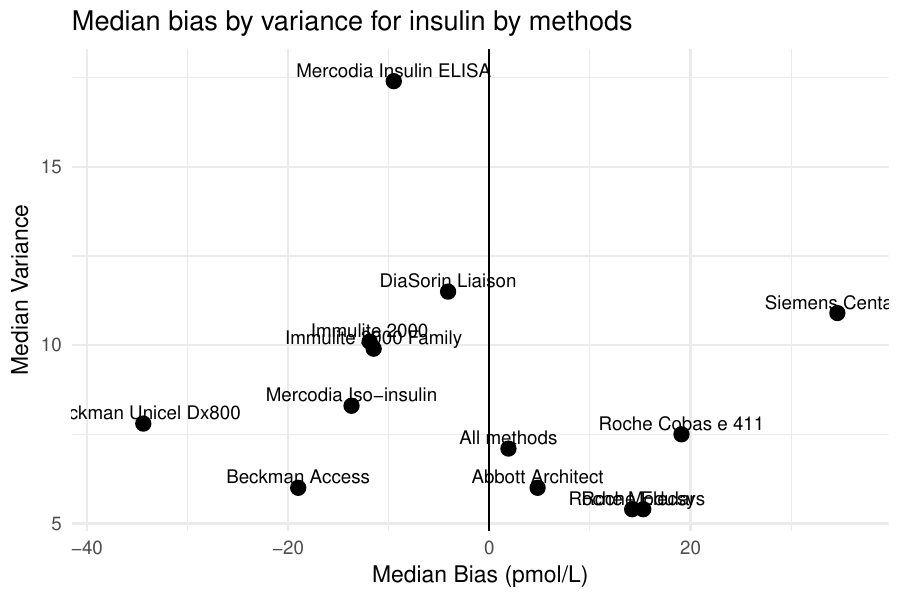}
 \caption{UK NEQAS Report for RLUH 27th May 2016, insulin bias and variance} 
 \label{InsulinBiasVar}
 \end{figure}

\begin{figure}    \centering
 \includegraphics[width=0.8\linewidth]{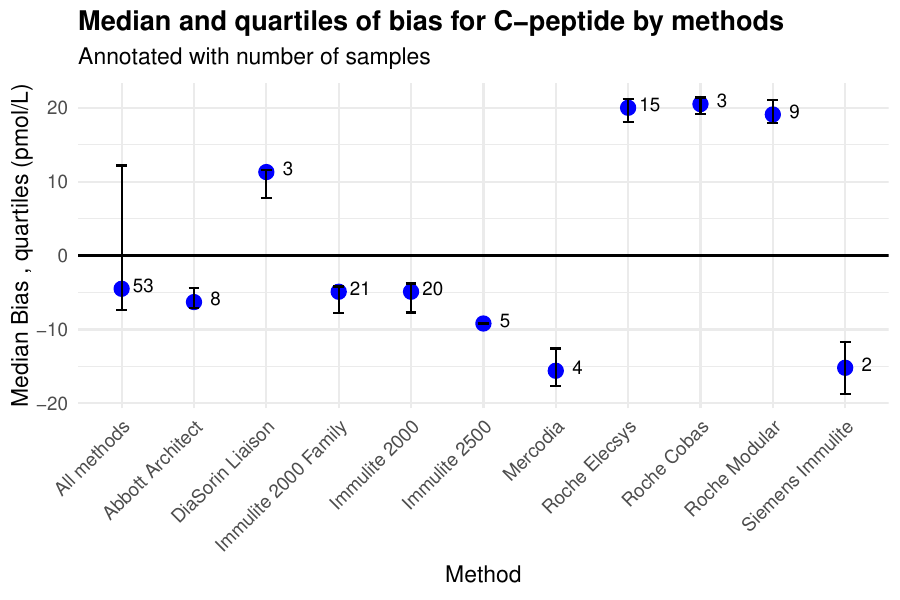}
 \caption{UK NEQAS Report for RLUH 27th May 2016, C-peptide bias} 
 \label{cpepBias}
 \end{figure}

We aim to improve the estimates of W and J by proficiency testing. They each report 15 estimated weights for people who weight 80 kg and the highest and lowest two measurements are excluded to calculate an `All Expert Trimmed Mean' (AETM), a 5\% trimmed mean which removes at least 10\% of values \citep{bickel65}.  
With the gold standard weighing method, the expected sample mean is 80kg. However, even with equal numbers of reported weights,  the AETM is expected to be 79.81 kg, so the target is a slight underestimate of the people's weights. 
This arises as the greater variance of J's results in more of her reports, which are biased upward, being excluded. The expected 95\% confidence interval for the target AETM is (77.6 kg, 82.0 kg). 
If W provides estimates for 5 men, and J provides estimates for 25 men (similar to the numbers for Beckman Access and Roche Elecsys in Figure \ref{rluh20260523}), the mean of all 30 values is expected to be 81.3 kg. 
The expected value of the AETM is almost the same 81.2 kg, 95\% confidence interval (78.6 kg, 84.0 kg), so the target for a batch of reported measurements could be quite an over-estimate. 
If W provides estimates for 25 men, and J provides estimates for 5 men, the mean of all 30 values is expected to be 78.7 kg. The expected value of the AETM is slightly more biased, 78.5 kg,  as W's estimates vary less, and are less likely to be excluded. The 95\% confidence interval is (76.9 kg,  80.1 kg), so the target for which W and J would be expected to aim would be very likely to be an underestimate.

It is clear that the target depends on the biases of the experts, and the proportion of results which they return. Proficiency testing like this cannot improve the accuracy of the experts. 

The main implications for UK NEQAS assessment of laboratory insulin measurements can be considered as follows. The  log transformed reference standard method is modelled by a standard normal, N(0,1),  and all log transformed laboratory methods follow normal distributions with laboratory specific means and variances. 

First, consider two laboratory methods, with means -1 and 1 respectively, both with standard deviation of 1\footnote{The variance of a mixture of two independent Normals is $\tau^2=p\sigma^2_1+(1-p)\sigma^2_2+p(1-p)(\mu_1-\mu_2)^2$}. For the symmetric case, $p=0.5,$ the trimmed mean is an unbiased estimator, but the standard deviation is 1.52 instead of 1.4, so the target has higher variance. 
However, if the laboratory with mean -1 provides 40\% (30\%, 20\%) of the measurements from which the target ALTM is estimated, the bias of the trimmed mean compared to the reference standard mean of zero increases to 0.22 (0.44, 0.65). The standard errors decrease to 1.50, 1.44, 1.32


We consider mixtures with $p=0.1, 0.3, 0.5; \mu_1 = -2,-1, \mu_2=1.0,0.5$ and fixed standard deviation 2, twice that of a standard normal random variable, to illustrate the bias and variance of the trimmed mean in general. From Figure \ref{rluh20260523} we see this is reasonable, as Immulite is about 2 standard deviations  below and Roche is about 1 standard deviation  above the ALTM.
 Numerical integration is used to find the mean, variance and standard deviation of the trimmed mean, $\nu_T,\zeta^2$ and $\zeta.$ Table \ref{quants} gives these parameters and the  medians, 10th and 90th quantiles  of the 10\% trimmed mean. It is clear that $T$ is biased as an estimator of the mean of $Y, E[Y]= p\mu_1+(1-p)\mu_2,$ and very biased for the reference standard mean of zero (unless the proportions and means are equal). The standard deviation is slightly inflated. Rather small differences between methods lead to   important degrees of bias, and even the medians  for Y, informally the most robust measure of the centre of a distribution,  are rather different from the correct mean. 
 
\subsection{Illustrating the degree of uncertainty using height and weight}

The prosecuting barrister and judge informed the jury that the test results were reliable, and that the only reasonable conclusion was that someone had given the babies insulin. ``In this case, the prosecution invite you to conclude \emph{that there can be no doubt} that someone intentionally added insulin" emphasis added [Y2533 page 27, lines 8-10, Judge's summing up 1, 4 July 2023]. 
No doubt, despite both readings for insulin being outside the range assessed by UK NEQAS of $<10-1000$ pmol/L \citep[\S7.1]{UKNEQAS25}. 

To illustrate what these claims entail, we relate them to height and weight in a few ways. Would there be no doubt about a recorded height for a person of 8 metres, measured using a 2.5 metre ruler (26'4''), about four times the height of a tall man, and therefore, like 4657 pmol/L, well outside the range of the measuring device?  Would a weight of 25 kgs (55 pounds) confirm the unusual height? The barrister and judge might retort that they would not be so silly as to accept a height recorded as 8 metres.

Of course, height and weight are easy to measure, and the barrister and judge assumed that blood test results could be treated as if they were equally reliable and repeatable.  In reality, we need to imagine trying to estimate a person's height and weight by peering at them standing at the other end of a large uneven field in fog at sunset. We then have to decide whether he or she is unusually tall and light weight, perhaps without considering whether the person is a man or a women. 

One can also consider the results using the patterns of blood level measurements.  Start from insulin results for children after a glucose tolerance test, which had mean 6.13, standard deviation 1.02 on the log scale \citep[Table 1]{colli19}. We can use an assumption of an underlying log-Normal distribution, and find the values for heights of English men and women equivalent to the values of 1099 pmol/L and 4657  pmol/L (7.00 log(pmol/L) and 8.45 pmol/L) for insulin. Statisticians should immediately recognise that the value for Baby L is not extreme. 
In 2024, mean heights for English women and men  were 162.1 cm (std. error 0.13 cm)  and 175.8 cm  (std. error 0.18 cm) respectively \citep[Table 1]{hse26bmi}. For those who think in feet and inches, these  heights are 5'4'' and  5'9''. Standard deviations of 6 cm and 7 cm for women and men are typical. 
Women's height quantiles equivalent to 1099 pmol/L and 4657  pmol/L are 1.67 metres (5'6") and 1.76 metres  (5'9"), which cannot possible be described as unusual. Men's height quantiles equivalent to 1099 pmol/L and 4657  pmol/L are 1.82 metres (6'0") and 1.92 metres  (6'4").

Next, consider the NEQAS standard, that measurements within 25\% of the mean are consistent with good performance. A simple approach would say that any estimate of the height of a 160 cm (5'3'') woman between 120 cm and 200 cm (3'11'' and 6'6'') would be acceptable. Similarly, any estimate of her weight, 64kg (10 stone 1 lb), between 48kg and 80kg would be acceptable (7 stone 8 lb to 12 stone 8 lb) 

In terms of assessing the quality of the heights and weights estimated in difficult conditions, another interpretation can be based on the results in figure \ref{CfInsulin}. Suppose we knew that the person was a man 5 foot 9 inches tall (175.8 cm), who weighed 170 pounds, 12 stone 2 pounds (77.3 kg). 
Several different observers give several estimates of height and weight at different distances and levels of lighting in the fog, with a total of 100 measurements. The sensible approach would be to compare each observer's values against the known height and weight. 
We might find that one person always overestimated by about 5 cm, with most estimates between  178.8 and 182.8 cm,
 and a second underestimated by about 8 cm, with typical range 164.6 cm to 171.cm.
 A third observer gave half her measurements in the range  175.5 cm to 180.8 cm, and one in four of her results were greater than 180.8 cm. With these three observers, the individual estimates of the height of a  175.8 cm tall man could easily range from 161 to 190 cm, or 5' 3'' to 6' 3''. 

The laboratory quality assurance method would exclude the lowest 10 and highest 10 results, and take the arithmetic average of the remaining 80 results. This target height would almost certainly not be 175.8 cm. If on another occasion the third observer were not present, but the height of the same man were being estimated, the target height would be lower unless the substitute observer was even more given to overestimation. The absence of the second observer would most likely increase the target height for the same man. 

In 2024, mean weights for English women and men  were 73.0kg (std. error 0.35kg)  and 86.2kg (std. error 0.48kg) respectively \citep[Table 2]{hse26bmi}. For those who think in stones and pounds these weights are 11 stone 7 pounds and 13 stone 8 pounds. The distributions are right skew, with standard deviations roughly 14kg and 15kg. 
The range of estimates of weights for a man weighing 86 kg (13 stone 7) could well be 69kg (10 stone 12) to 114kg (17 stone 13). 

Indeed, if we consider weight as being as awkward to estimate as C-peptide, it is reasonable and plausible, to think that the distant fog-obscured measurements of weight would be even less accurate. 
%
 \citet{maddaloni22} remarks ``However, at the current time, C-peptide results from routine methods are not adequately standardised. Even although the standardisation process has been approved and standardisation materials are available, manufacturers have still not adjusted their calibration."

\subsection{Association between insulin and C-peptide}

The asserted relationship between insulin and C-peptide was an essential part of the prosecution in R v Letby. The Chester Standard reported the following statements given by two doctors at CoCH during the trial \citep{CS24112022}:
\begin{itemize}
\item ``The [...] C-peptide reading [for
child F] should, for natural insulin, [...] be even higher [than 4,657] in this context [...]
but it is `very low'. The ratio of C-peptide/insulin is marked as `0.0', when it should be `5.0-10.0'. Dr
[X] says the [...] c-peptide reading should be at 20,000-40,000 to correlate with the insulin reading
in this test. The doctor says this insulin result showed Child F had been given a pharmaceutical form
of insulin administered, and he ‘should have never received it'. "
\item ``The doctor says the cortisol reading was `normal', the insulin at
a reading of 4,657 was `too high for a baby who has a low blood sugar'. The doctor says it would
be expected, with a baby in low blood sugar, for insulin to stop being produced, so that would also
be low. The [...] c-peptide reading of `less than 169' does not correlate with the insulin reading. The
insulin and [C-peptide] readings would be `proportionate' with each other. The doctor says it was
likely insulin was given as a drug or medicine, rather than being produced by Child F, to account for
this insulin reading.' "
\end{itemize}

We have found no research evidence to support the assertion that the ratio should be `5.0-10.0', let alone an article reporting research consistent with the international standard for diagnostic procedures \citep{bossu15,cohen16}. 

However, analysis of a set of results from RLUH laboratory \citep{FOI-insulin23} showed that rather more than half, 64\%, of the 1,305 readings fell outside the ``expected ratio" of 5-10. This is shown in Figure \ref{inscpep_FOI}, which plots the logarithms of these measurements. Points between the two straight lines shown are within the `expected ratio'. This result should be interpreted with caution as the dataset is observational, and we do not know whether any of the patients were receiving exogenous insulin, the age of the patients, or whether they had underlying medical conditions. Nevertheless, it is indicative that there might be a very substantial problem with the `expected ratio'. Given the demonstrated uncertainty in insulin and C-peptide assay test results, this may be because of the difference between the expected biological response and the measured response. 

\citet[Table 2]{zamir2024} reports a median C-peptide to insulin ratio\footnote{Research articles use insulin:C-peptide ratios, but the trial used the inverse, C-peptide:insulin ratio so published results have been inverted.} of 2.38 (with interquartile range 1.82 to 2.94) for very low birth weight neonates approximately one week old, and median  C-peptide:insulin 2.86 (IQR 2.13, 4.00) at about 36 weeks postmenstrual age. The full dataset is not provided, so the ranges are unknown, but rather more than 75\% of results were less than the lower limit of 5 the doctors used. 
\cite{Salis2017} report a mean ratio of 0.65 for neonates below 32 weeks, compared to 0.78 over all infants in the study.
Again, individual data are not provided, but Figure 1 in \cite{Salis2017} shows some infants between 28 and 32 weeks with log insulin to c-peptide ratios greater than 2, corresponding to c-peptide to insulin ratios less than 0.14. This is more extreme than the recorded c-peptide insulin ratio for Baby L (0.24).  \cite{Salis2017} also shows a slight negative correlation between age and insulin c-peptide ratio, indicating that we would expect more premature neonates to have lower c-peptide to insulin ratios.


The ratio of insulin to C-peptide for the pairs (4657pmol/L, 169 pmol/L) and (1099 pmol/L, 264 pmol/L) was regarded as very unusual. It is very difficult to provide an assessment of how unusual; ordinarily the sensible response would be to repeat the measurement process on the blood sample, or to take a new blood sample. 
To illustrate how the difficulties of measurement could affect the ratio, consider body mass index (BMI), weight in kg divided by height in metres squared, kg/m$^2$. This is a standard way to assess whether height and weight are in suitable proportion -- or have a reasonable ratio. 

If we simply used the average standard of 25\% Pbias accepted by NEQAS, a women with height 1.6m and weight 64kg, whose body mass index was 25 kg/m$^2$ could be described as having a BMI between 12 and 56 kg/m$^2.$ 
A man 175.8 cm tall who weighed 77.3 kg would have BMI of 25 kg/m$^2.$ The NEQAS range 58kg to 97kg for weight gives a range of BMI of 18.8 kg/m$^2$  to 31.4 kg/m$^2$,  for height 161 cm  a range of 22.4 kg/m$^2$ to 37.4kg/m$^2$, and for height 190 cm a range of 16kg/m$^2$ to 27kg/m$^2$. Even a less extreme interpretation of the difficulty of measuring blood insulin and C-peptide levels gives a range of BMI from almost dead from anorexia to severely obese. If one eye witnesses picked out a very thin man and another an obese man, the lack of reliability of at least one eye witness would be evident.

\section{Thirlwall inquiry and laboratory blood tests}

The Royal Statistical Society offered support to the Thirlwall Inquiry in understanding the statistical aspects and making effective use of existing data \citep{RSS-thirlwall23}. The authors of this article also offered their expertise. The offers were rejected.

According to the Thirlwall inquiry, there was ``no reason to think that the machines were not properly calibrated or that there was any error in the process". 
Relevant paragraphs are quoted here.
\begin{quote}

26. There have been some suggestions from different quarters outside the Inquiry that the testing carried out was in some way defective. The evidence to the Inquiry was to the contrary effect. Dr Milan explained first in writing and then clearly in oral evidence that the quality assurance process at the laboratory enabled her to be sure the test results were accurate. She stated: “We wouldn’t have even measured the sample if we weren’t sure that the analyser was performing appropriately that day. And then with the results, we have to double-check that the -- it’s a quality control procedure before we even release a result on to an electronic system to be communicated.”

49. This is what is to be expected of a laboratory providing such an important service. There is no reason to think that the machines were not properly calibrated or that there was any error in the process. Immune assay tests of this type are widely used. They are relied upon in every hospital in the land. External criticism has been made that the test does not distinguish between exogenous and endogenous insulin, but that is to overlook the other part of the test -- the use of the C-peptide -- which gives a robust basis to say that the insulin is exogenous.

50. None of the Core Participants sought to explore, still less challenge, any of Dr Milan’s evidence. 
    
\end{quote}

This betrays a complete lack of understanding of the concepts of measurement uncertainty, as there is always variation in laboratory tests, even with a well-calibrated machine. There is no mention in the Thirlwall Report of this uncertainty. The report also appears to assume that uncertainty in two measurements reduces overall uncertainty, by naively suggesting that the even less well validated  C-peptide measurements can compensate for the variation due to the methods used for insulin. 

We believe that the analysis in this paper demonstrates that, contrary to the comments in the Thirlwall report above:\\
1) there is substantial `error in the process',\\
2) a test being relied on by a hospital, does not render it appropriate for forensic investigation, and\\
3) the test does not give a `robust basis' to determine the administration of insulin.

The  chapter in the report on insulin and C-peptide makes no mention of the need to improve laboratory measurements, obtain reference standards for insulin and C-peptide, obtain reference standards for the joint distribution of these hormones and blood glucose, and carry out a proper scientific  evaluation of the diagnostic value of insulin C-peptide ratios \citep[Ch 34]{ThirlwallVol3}.

Dr Brearey's ignorant suggestion, ``that a nationally agreed process for the testing and reporting of insulin
and C-peptide results should be developed",  is naively endorsed: ``On behalf of the Countess, Mr Andrew Kennedy KC supported the evidence of Dr Brearey, \ldots"\citep[34.17]{ThirlwallVol3}, ignoring the UK NEQAS work.  Instead, the report suggests that guidance on ``red flag scenarios" for hypoglycaemia, elevated insulin  and low C-peptide should be made mandatory.  There is no consideration of a cost-benefit analysis of this increased reporting, in the context of the large measurement error inherent in the tests.

Unless the quality and conceptual issues with the testing are rigorously addressed, using proper statistical designs and analyses, the statement in the Thirlwall Report ``There is no doubt that the significance of high insulin low C-peptide in the presence of hypoglycaemia should be well understood" is vacuous.

\section{Reasonable conclusions}

``The status quo that all laboratory measurements are perceived as accurate is neither tenable nor justified" \citep[page 5]{ismail26}. 

It is regrettable that a century after the development of methods to provide reliable and repeatable measurements, the UK NEQAS allows manufacturers and laboratories to persist in not attempting to achieve a consistent standard. The quality control approach of the UK NEQAS does not include using high quality methods to establish reliable estimates of the insulin or C-peptide in the samples which are sent out to laboratories. The approach does not even estimate the sources of the differences in measurements in order to provide accurate and detailed feedback about different sources of bias. This is a major defect.

Blunders at a rate of at least 6\% of tests are regarded as acceptable, and thereafter 10\% or 20\% of measurements are discarded in trimming.  Even without consideration of variation which might be introduced by patient characteristics, transport conditions and duration or technicians' skill, the  variation between laboratories, manufacturers and methods is substantial.  The approach to quality control requires far more rigorous statistical and scientific design and analysis. The degree of inaccuracy must be reduced, and the recording of unusual values need to be reformed.  The impact of other sources of variation should be assessed, so that recorded values of insulin, C-peptide and IGH are closer to being measurement of standard quantities.

Give the vagueness of immunoassay measurements, doctors have to make subjective corrections in order to interpret test results. It seems that doctors do prefer to use the same laboratory, so that they can calibrate results against their observations on their patients, and results for other patients.  However, if a doctor familiar with results from Beckman (mean 49 pmol/L) received results from Siemans (mean 87pmol/L), she could easily be confused. 

It is clear that there is no objective standard against which to judge whether 4,657 pmol/L is a big number and $< 169$ pmol/L is a small number. A reliable diagnosis of exogenous insulin ought to be based on reliable, repeatable evidence. However, the publications cited indicate that few or none of the essential items for reporting diagnostic accuracy studies have been considered or evaluated \citep{bossu15,cohen16}.


This article demonstrates that no expert can be confident of their interpretation of a single measurement or pair of measurements of insulin or C-peptide, particularly if there is no valid glucose reading. 

The only reasonable conclusion is that the laboratory measurements recorded for babies F and L in R v Letby were unreliable. Further, these laboratory tests have formed a central part of the evidence in other criminal trials, for example the cases of Colin Norris \citep{Jones2023} and Victorino Chua \citep{Marks2018}, where they were used as evidence that these nurses had administered insulin to patients, resulting in their death. Both are currently serving life sentences. Any interpretation that there was evidence of harm on the basis of these laboratory measurements would rely on a confident assertion based on a very subjective opinion, unsupported by scientific evidence.

We regard good statistical design and analysis as the proper foundation of quality assessment, for laboratory measurements and for forensic evidence. Ethical practice requires statistics \citep{jlh95jap}. The RSS has publicly recommended that statutory inquiries should include data and statistical issues from the outset of any inquiry, as a \emph{de facto} requirement, in order for effective and efficient work to be done \citep{RSS24Inquiries}. Despite this, the Society did not respond publicly to the report published by the Thirlwall Inquiry, which included several recommendations with statistical implications, but no recognition of the need for expert statistical input. The Society has written to the Department for Health and Social Care to offer statistical expertise in implementing the recommendations of the Thirlwall Inquiry. It remains to be seen whether this offer will be accepted.

Statisticians need to consider whether ethical behaviour is only the responsibility of individuals, or whether professional societies should play a role in reporting gross failures which have serious consequences for national institutions and communities as well as isolated people. 

\section{Declaration of interest}
Both authors have provided pro bono expert witness reports to the Criminal Cases Review Commission in the case R v Lucy Letby.




\section{Acknowledgments}
The authors thank  anonymous colleagues for  valuable discussions.

\newpage

\newpage

\begin{table}[!htbp]     \begin{center}
  \caption{ {\bf Distribution of 10\% trimmed mean for a mixture of 2 normal distributions} \\
 Reference standard has mean 0, standard deviation 1.\\
Trimmed mean of Y $\sim$  mixture of 2 normal distributions, with probability $\pi_1$ for first variable,\\ 
 means $\mu_1$ \& $\mu_2,$ variances $\sigma^2 = 2^2.$ E[Y]= $\pi_1\mu_1+(1-\pi_1)\mu_2.$\\
 Medians, 10th and 90th quantiles;  mean $\nu_t$, variance $\zeta_t^2$ and standard deviation $\zeta_t.$}
  \label{quants} 
\begin{tabular}{cccrrrrrrr} \\[-1.8ex]\hline 
\hline \\[-1.8ex] 
&&&\multicolumn{5}{c}{\underline{\hspace{3em} Original variable Y \hspace{3em}}}&\multicolumn{2}{c}{\underline{ALTM}}\\
$\pi_1$ & $\mu_1$ & $\mu_2$ &E[Y]& sd[Y] & q10 & Median & q90&$\nu_t$ &  $\zeta_t$ \\ 
\hline \\[-1.8ex] 
0.1& -1& 1& 0.8& 2.09& -2.67& 0.82& 4.2& 0.81& 2.11\\ 
0.3& -1& 1& 0.4& 2.20& -3.27& 0.43& 3.97& 0.41& 2.23\\ 
0.5& -1& 1& 0.0& 2.24& -3.68& 0.00& 3.68& 0.00& 2.27\\  \\
0.1& -2& 1& 0.7& 2.19& -3.03& 0.77& 4.19& 0.73& 2.21\\ 
0.3& -2& 1& 0.1& 2.43& -4.05& 0.20& 3.94& 0.12& 2.48\\ 
0.5& -2& 1& -0.5& 2.50& -4.59& -0.50& 3.59& -0.50& 2.57\\ \\
0.1& -1& 0.5& 0.35& 2.05& -3.04& 0.36& 3.71& 0.35& 2.08\\ 
0.3& -1& 0.5& 0.05& 2.11& -3.45& 0.06& 3.51& 0.05& 2.14\\ 
0.5& -1& 0.5& -0.25& 2.14& -3.76& -0.25& 3.26& -0.25& 2.17\\ \\
0.1& -2& 0.5& 0.25& 2.14& -3.34& 0.29& 3.69& 0.27& 2.16\\ 
0.3& -2& 0.5& -0.25& 2.30& -4.14& -0.19& 3.45& -0.23& 2.35\\ 
0.5& -2& 0.5& -0.75& 2.36& -4.62& -0.75& 3.12& -0.75& 2.41\\ 
\hline \\[-1.8ex] 
\end{tabular}        \end{center}
\end{table}

\begin{figure}    \centering
 \includegraphics[width=0.8\linewidth]{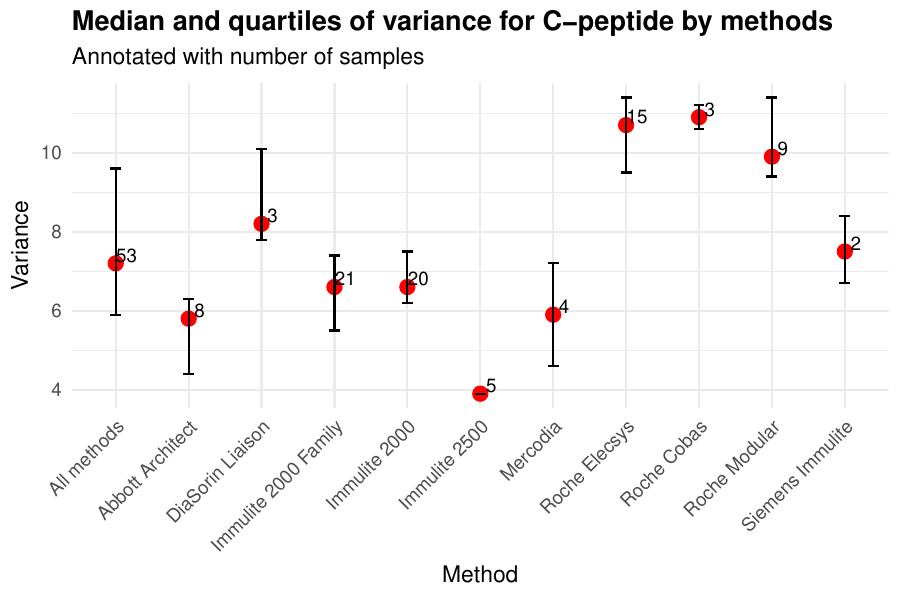}
 \caption{UK NEQAS Report for RLUH 27th May 2016, C-peptide variance} 
 \label{cpepVar}
 \end{figure}  

\begin{figure}    \centering
 \includegraphics[width=0.8\linewidth]{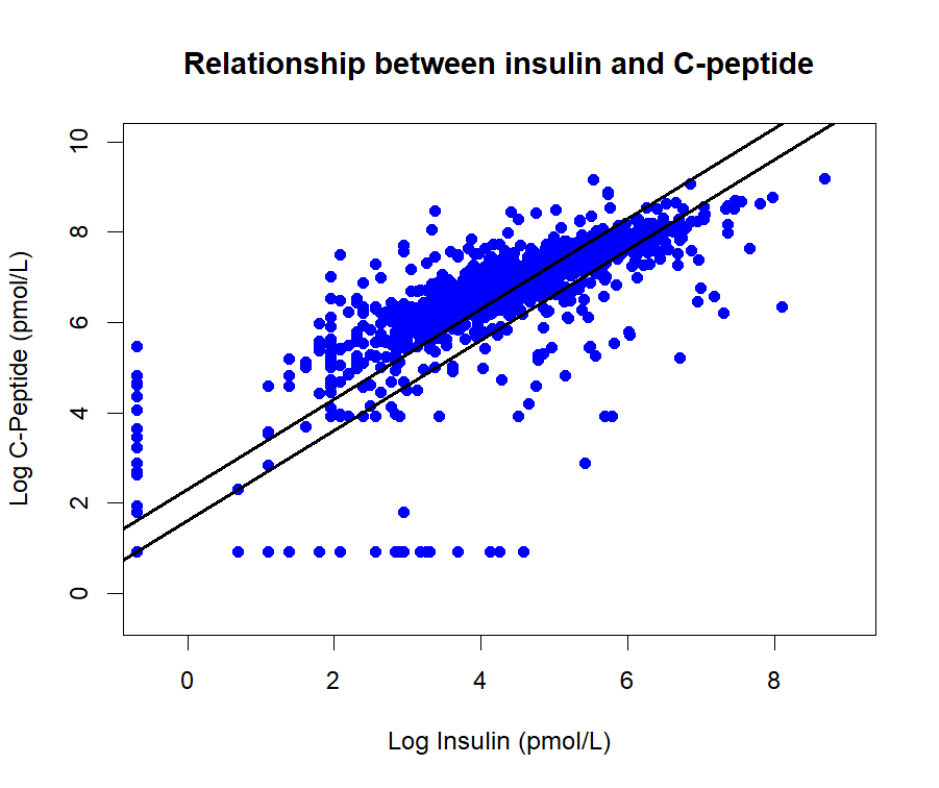}
 \caption{Logarithm of c-peptide against logarithm of insulin for data from a Freedom of Information request sent to the Liverpool University Hospitals NHS Foundation Trust \cite{FOI-insulin23}. Straight lines show where the ratio of c-peptide to insulin is 5 or 10.} 
 \label{inscpep_FOI}
 \end{figure}

\end{document}